\documentclass[aps,prl,reprint,floatfix,superscriptaddress,amsmath,amssymb]{revtex4-2}
\usepackage[T1]{fontenc}
\usepackage{lmodern}
\usepackage{graphicx}
\usepackage{bm}
\usepackage[colorlinks=true,linkcolor=black,citecolor=blue,urlcolor=blue]{hyperref}
\newcommand{\bk}{\mathbf{k}}
\newcommand{\bp}{\mathbf{p}}

\newcommand{\bx}{\mathbf{x}}
\newcommand{\bS}{\mathbf{S}}

\newcommand{\gA}{\bm{\mathcal A}}
\newcommand{\st}{\mathrm{st}}
\newcommand{\un}{\mathrm{un}}
\newcommand{\eps}{\epsilon}
\newcommand{\hv}{\mathsf H}

\newcommand{\U}{\mathsf U}
\newcommand{\adj}{\mathsf T}
\newcounter{emappendix}
\renewcommand{\theemappendix}{\Alph{emappendix}}
\newcommand{\emappendix}[1]{\par\refstepcounter{emappendix}\setcounter{equation}{0}\renewcommand{\theequation}{\theemappendix\arabic{equation}}\def\theHequation{\theemappendix\arabic{equation}}\textit{Appendix~\theemappendix. #1}---\ignorespaces}
\hypersetup{pdftitle={Lensing and trapping of magnons from real-space quantum geometry},pdfauthor={Giandomenico Palumbo}}
\begin{document}

\title{Trapping and lensing of magnons from real-space quantum geometry}
\author{Giandomenico Palumbo}
\affiliation{CFisUC, Department of Physics, University of Coimbra, Rua Larga, 3004-516 Coimbra, Portugal}

\begin{abstract}
We show that the real-space symplectic quantum metric of magnons governs trapping and lensing in a collinear ferromagnet. A smooth rotation of the anisotropy axes induces this metric without tilting any spin. At the band minimum its trace generates a potential whose sign depends on the dispersion of the pairing partner. In linear spin-wave theory on a square lattice, we show that rotating even a single axis binds a magnon for orthogonal neighboring axes, but never for parallel ones. The symplectic quantum metric is also responsible for the deflection of magnon beams, and this deflection measures the coupling that sets the binding energy. Our results show how real-space quantum geometry shapes magnon dynamics.
\end{abstract}
\maketitle
\lefthyphenmin=2
\righthyphenmin=3
\emergencystretch=0.8em

\textbf{Introduction}---The quantum metric measures the distance between quantum states that depend on continuous parameters~\cite{Provost1980,Resta2011,OanceaMielingPalumbo2026}. When the parameters are the spatial coordinates, it describes how a local state varies in space. For cold atoms, the spatial dependence of the internal states gives rise to a geometric scalar potential~\cite{Dalibard2011}. In magnetic systems, the real-space quantum geometry of the spin configuration enters the classification of magnetic textures~\cite{ShinadaNagaosa2026} and the lensing of electrons~\cite{OnishiPaulFu2026}.\\
Recently, the momentum-space quantum geometry of magnons has been related to Hall transport~\cite{Syljuasen2025}, light-magnon coupling~\cite{Yuan2026} and localization in flat bands~\cite{YingZhou2026}, while a real-space marker has been used to study localization near dislocations~\cite{SajiTroncoso2026}. Of particular interest is the symplectic quantum metric of bosonic Bogoliubov quasiparticles introduced in Ref.~\cite{TesfayeEckardt2025} for arbitrary parameters. In a chiral soliton lattice, for instance, its momentum derivative contributes to the velocity of a magnon wave packet~\cite{Chatterjee2026}.
Spin waves can be steered by varying the magnetic field~\cite{Davies2015,Davies2017,Whitehead2019} or the film thickness~\cite{Stigloher2016,Lens2016,Whitehead2018}. Spin-wave focusing has also been observed with a Fresnel lens~\cite{Fresnel2020}. Moreover, noncollinear spin configurations generate effective gauge fields~\cite{Dugaev2005,vanHoogdalem2013} and can focus magnons~\cite{Saji2023}. A magnetic skyrmion can both scatter and bind magnons~\cite{Schutte2014}. Magnons can also be localized at domain walls~\cite{Winter1961}, in dipolar field wells~\cite{Dipole2017}, in bent magnetic wires~\cite{Gaididei2018} and in random-anisotropy magnets~\cite{Garanin2023}.\\
Moreover, in a collinear ferromagnet, a transverse magnetic anisotropy gives rise to an elliptical precession of the spins and to a squeezed magnon vacuum~\cite{KamraBelzig2016,KamraBelzigBrataas2020}. In such a system with rotating anisotropy axes, Dugaev and Bruno derived a gauge coupling and a spin current due to vacuum fluctuations~\cite{DugaevBruno2007}. The precession also acquires a Hannay angle~\cite{Ruckriegel2020}, whose detection by means of nitrogen-vacancy centers has been proposed in Ref.~\cite{Osterholt2024}.\\
In this Letter, we show that the real-space symplectic quantum metric of magnons gives rise to a geometric potential even in the absence of a real-space Berry curvature. In particular, we find that two ferromagnets with the same gap, effective mass and quantum metric at the band minimum can have geometric potentials of opposite sign. The sign is fixed by the curvature of the band at the momentum of the pairing partner. We show that for staggered orthogonal axes even a rotation at a single site binds a magnon. Finally, for a smooth Gaussian rotation, we relate the deflection of a magnon beam to the coupling that determines the binding energy, and we verify this relation by solving the spin-wave equations on the lattice.

\textbf{Real-space quantum geometry of magnons}---We consider spins $S\geq1$ on a square lattice with nearest-neighbor ferromagnetic exchange $J_{\rm ex}>0$ in a magnetic field along $z$,
\begin{equation}
	H=-J_{\rm ex}\sum_{\langle ij\rangle}\bS_i\cdot\bS_j-h\sum_iS_i^z
	-D\sum_i(\mathbf n_i\cdot\bS_i)^2 ,
	\label{eq:spin}
\end{equation}
where $\bS_i$ is the spin operator at site $i$, $\langle ij\rangle$ denotes pairs of nearest neighbors and $h$ is the magnetic field in units of energy. The last term is a single-ion anisotropy of strength $D$ along the local axis $\mathbf n_i=(\cos\alpha_i,\sin\alpha_i,0)$, which is perpendicular to the field. For $D>0$ ($D<0$) it is an easy (hard) axis. The axes are directors, so that $\alpha_i$ and $\alpha_i+\pi$ describe the same crystal field. The classical energy of the state polarized along $z$ is independent of all $\alpha_i$. To leading order in the Holstein--Primakoff expansion~\cite{HolsteinPrimakoff1940}, we obtain, up to a constant, the magnon Hamiltonian
\begin{equation}
	H_2=\sum_\bk\eps_\bk b^\dagger_\bk b_\bk
	-\frac{g}{2}\sum_i\left(e^{2i\alpha_i} b_i^{\dagger 2}+\mathrm{H.c.}\right).
	\label{eq:magnon}
\end{equation}
Here $b_i^\dagger$ creates a magnon at site $i$ and $b_\bk$ is the Fourier transform of $b_i$. The bare dispersion is $\eps_\bk=A+f_\bk$ with $f_\bk=-2J(\cos k_x+\cos k_y)$, where $J=J_{\rm ex}S$ is the hopping amplitude, $g=DS$ is the pairing amplitude and $A=h-g+4J$ is the on-site energy. We set the lattice spacing and $\hbar$ to unity. We assume $A-4J>|g|>0$, which ensures stability for every configuration of the axes (Appendix~\ref{app:spin}).
We write $e^{2i\alpha_i}=s^{x_i+y_i}e^{2i\theta_i}$, where $(x_i,y_i)$ are the integer coordinates of site $i$ and $\theta_i$ is the rotation angle of the local axis with respect to a reference configuration. For $s=+1$ the reference axes are parallel (uniform), while for $s=-1$ they differ by $\pi/2$ on the two sublattices (staggered). The subscripts $\un$ and $\st$ denote the two cases, and a subscript $s$ stands for either of them. At constant $\theta$ the anisotropy couples magnons with momenta $\bk$ and $\mathbf Q-\bk$, where $\mathbf Q=\mathbf0$ and $(\pi,\pi)$ for uniform and staggered axes, respectively. Their bare dispersions are $A+f_\bk$ and $A+s f_\bk$.
In the basis $(b_\bk,b^\dagger_{\mathbf Q-\bk})^T$ the polarization of a magnon is described by the spinor~\cite{Colpa1978,LeinSato2019}
\begin{equation}
	w_\bk=\begin{pmatrix}\cosh r_\bk\\ e^{-2i\theta}\sinh r_\bk\end{pmatrix},
	\qquad \tanh 2r_\bk=\frac{g}{\bar\eps_\bk}.
	\label{eq:mode}
\end{equation}
It is normalized as $w_\bk^\dagger\eta w_\bk=1$ with $\eta=\mathrm{diag}(1,-1)$. Here $r_\bk$ is the squeezing parameter, $\bar\eps_\bk$ is the mean of the two bare energies and $\Delta_\bk=\sqrt{\bar\eps_\bk^2-g^2}$. We denote the energy of the magnon by $E_\bk$. For uniform axes $\bar\eps_\bk=\eps_\bk$ and $E_\bk=\sqrt{\eps_\bk^2-g^2}$. For staggered axes $\bar\eps_\bk=A$ and $E_\bk=f_\bk+\Delta$, where $\Delta=\sqrt{A^2-g^2}$. In the latter case the magnon disperses even though its polarization is independent of momentum.
The indefinite inner product entering the magnon Chern numbers~\cite{Shindou2013} and the symplectic Hopf invariant~\cite{TesfayePalumbo2026} also defines the symplectic quantum metric $g^{\rm s}_{ij}$~\cite{TesfayeEckardt2025}. Let $P=ww^\dagger\eta$ be the projector onto the mode $w$. For a smooth rotation $\theta(\bx)$, we fix $\bk$ and differentiate $w=w_\bk[\theta(\bx)]$ with respect to the spatial coordinates. With $i,j=x,y$ now labeling spatial directions, we obtain
\begin{align}
	g^{\rm s}_{ij}&=\mathrm{Re}\,[(\partial_i w)^\dagger\eta(1-P)\partial_jw],
	\label{eq:definition}\\
	g^{\rm s}_{ij}&=-\chi_\bk\,\partial_i\theta\,\partial_j\theta,\qquad
	\chi_\bk=\sinh^2 2r_\bk=\frac{g^2}{\Delta_\bk^2}.
	\label{eq:metric}
\end{align}
The factor $\chi_\bk$ increases with the squeezing and sets the magnitude of the metric. The negative sign follows from the negative norm of the complementary mode.
This symplectic quantum metric differs from the real-space marker of Ref.~\cite{SajiTroncoso2026}, which is built from commutators of the spectral projector with the position operator. The symplectic quantum metric of the two-mode squeezed vacuum with respect to $\theta$ is $+\chi_\bk$ per distinct pair~\cite{HoldsworthAgarwal2026,Kamra2019} (Appendix~\ref{app:spin}). Momentum-dependent squeezing can also determine the range of correlations~\cite{Verma2026}.
Notice that topology can constrain the quantum volume~\cite{PalumboCalibrated2026} of momentum-space Bloch bands. In our case the local polarization depends on a single angle. Both the real-space Berry curvature and $\det g^{\rm s}$ vanish identically. The trace remains finite wherever the axes rotate, even for staggered axes where the momentum-space metric vanishes. For circular precession ($g=0$) the real-space metric vanishes as well.

\textbf{Geometric potential and magnon trapping}---A magnon at the band minimum $\bk=\mathbf0$ is paired with a magnon at $\mathbf Q$. For uniform axes the partner lies at the minimum of the bare band, while for staggered axes it lies at the maximum. The corresponding curvatures have opposite signs. For a smooth rotation we write the magnon as the local spinor $w$ multiplied by a slowly varying envelope $\psi$. Minimizing the energy with respect to the phase of $\psi$ gives, to second order in spatial gradients, the geometric potentials for staggered and uniform axes (Appendix~\ref{app:proof})
\begin{equation}
	R_{\st}=J\,\mathrm{tr}\,g^{\rm s},\qquad
	R_{\un}=-\frac{J}{\cosh 2r_{\mathbf0}}\,\mathrm{tr}\,g^{\rm s}.
	\label{eq:edgeR}
\end{equation}
Here $\mathrm{tr}\,g^{\rm s}=g^{\rm s}_{xx}+g^{\rm s}_{yy}$, and the subscript $\mathbf0$ denotes $\bk=\mathbf0$, where the metric is also evaluated. Since $\mathrm{tr}\,g^{\rm s}=-\chi_{\mathbf0}|\nabla\theta|^2$, the geometric potential is attractive for staggered axes and repulsive for uniform axes.
One can choose the parameters of the two magnets so that their gaps, effective masses and band-edge spinors coincide (Appendix~\ref{app:proof}). For the same rotation their metrics at the band minimum are then identical, but the geometric potentials still have opposite signs.
The existence of a bound state can be established directly on the square lattice, without assuming that the rotation is smooth. 
Let $e^{2i\theta_i}$ tend to unity at infinity. We denote the energy of a magnon in the presence of the rotation by $\omega$ and the edge of the continuum by $\omega_s=E_{\mathbf0}$. For staggered axes any nonconstant $e^{2i\theta_i}$ gives rise to at least one magnon with $0<\omega<\omega_{\st}$. For uniform axes no rotation produces a magnon below $\omega_{\un}$.
To understand the geometric origin of this result, consider the local spinors $w_i=w_{\mathbf0}(\theta_i)$ of Eq.~\eqref{eq:mode}, with the reference sublattice phase removed. Their squared symplectic overlap~\cite{TesfayeEckardt2025} deviates from unity by
\begin{equation}
	\mathcal D_{ij}\equiv |w_i^\dagger\eta w_j|^2-1
	=\chi_{\mathbf0}\sin^2(\theta_i-\theta_j).
	\label{eq:overlap}
\end{equation}
Here $i$ and $j$ label lattice sites again. For a smooth rotation and a bond along the unit vector $\hat a$, with $a=x,y$, $\mathcal D_{i,i+\hat a}$ reduces to $-g^{\rm s}_{aa}$ to leading order in gradients.
Equation~\eqref{eq:overlap} also applies to a finite rotation at a single site.
For staggered axes each bond with $\mathcal D_{ij}>0$ lowers the energy of a trial magnon whose envelope is constant across the bond. In two dimensions the kinetic energy cost of making this envelope decay at large distances can be made arbitrarily small. A single such bond therefore suffices for binding. For uniform axes the unperturbed band minimum is a lower bound for all orientations of the axes. We give the proof in Appendix~\ref{app:proof}. For weak binding in scalar lattice models see Ref.~\cite{Kholmatov2021}.
\begin{figure*}[t]
\centering
\includegraphics[width=\textwidth]{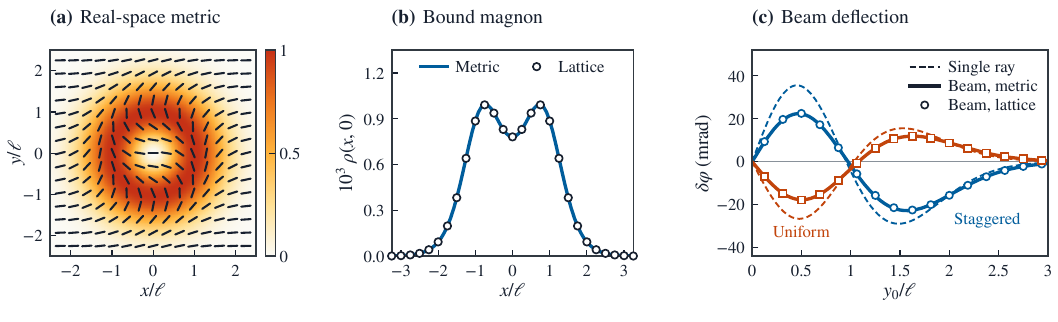}
\caption{Lensing and trapping for the Gaussian rotation~\eqref{eq:gauss}. (a) The color gives $-\mathrm{tr}\,g^{\rm s}$ divided by its maximum. The bars show the local axis on one sublattice. (b) Central cut through the lowest bound mode for staggered axes. The circles give the normalized spin reduction $\rho_i\propto |u_i|^2+|v_i|^2$, where $u_i$ and $v_i$ are the particle and hole amplitudes of the mode, and the line gives and the line gives the probability density from Eq.~\eqref{eq:trap}. Both densities sum to unity over the lattice.
	(c) Deflection as a function of impact parameter for $\bk_0=(\pi/2,0)$. The dashed lines give the single-ray angle~\eqref{eq:angle}. The solid lines give the mean angle of a Gaussian beam of rms width $\ell/4$ at $x=0$, obtained from Eqs.~\eqref{eq:Rs} and \eqref{eq:Ru}, and the symbols give the exact spin-wave dynamics on the lattice. In all panels $A=16.5J$, $g=12J$, $\ell=12$ and $\theta_0=\pi$.}
\label{fig:geometry}
\end{figure*}\\
\textbf{Magnon bound state}---For a Gaussian rotation centered at the origin, we obtain
\begin{align}
	\theta(\bx)&=\theta_0 e^{-|\bx|^2/(2\ell^2)},\label{eq:gauss}\\
	-\mathrm{tr}\,g^{\rm s}&=\frac{\chi_\bk\theta_0^2}{\ell^2}\,
	\frac{|\bx|^2}{\ell^2}\,e^{-|\bx|^2/\ell^2},\label{eq:trace}
\end{align}
where $\theta_0$ is the rotation angle at the center and $\ell$ is the width of the rotation. Although the rotation angle is largest at the origin, the magnitude of the metric is maximal on the circle $|\bx|=\ell$ [Fig.~\ref{fig:geometry}(a)]. The attractive potential for staggered axes thus has a minimum along this circle. Retaining the lattice kinetic energy, we obtain the effective Hamiltonian relative to the continuum edge,
\begin{equation}
	H_{\rm eff}=J(4I-\adj)-J\chi_{\mathbf0}|\nabla\theta|^2 ,
	\label{eq:trap}
\end{equation}
which acts on the envelope $\psi$. Here $I$ is the identity and $\adj$ is the adjacency matrix of the lattice, with $\adj_{ij}=1$ for nearest neighbors and zero otherwise.
Figure~\ref{fig:geometry}(b) compares the density of the lowest state of Eq.~\eqref{eq:trap} with the local spin reduction obtained from the coupled spin-wave equations. Both exhibit a local minimum at the center of the ring. 
The binding energies $E_b=\omega_{\st}-\omega$ of the two calculations also agree closely. For the same parameters, we find that a single axis rotated parallel to its neighbors binds the magnon much more strongly.
In units of $\ell$ and $J/\ell^2$, the continuum limit of Eq.~\eqref{eq:trap} depends on a single dimensionless coupling $\beta=\chi_{\mathbf0}\theta_0^2$. 
For $\beta\ll1$ the binding energy is exponentially small, $E_b\sim(J/\ell^2)e^{-4/\beta}$~\cite{Simon1976}.
The deflection of a magnon beam provides a direct measure of $\beta$ even when the bound state is difficult to resolve.\\
\textbf{Lensing of magnons}---At finite momentum the orientation of the gradients relative to the incident beam becomes relevant. A local rotation $b_i=e^{i\theta_i}\tilde b_i$ transfers the phase of the pairing to the hopping. For a smooth, single-valued and localized $\theta$, the term linear in $\nabla\theta$ in the local dispersion gives no net deflection. We can therefore express the leading correction $R_s$ to the ray Hamiltonian $E_\bk$ as a contraction of the real-space metric with a momentum-dependent tensor.\\
Writing $f_i=\partial_{k_i}f_\bk$, $f_{ij}=\partial_{k_i}\partial_{k_j}f_\bk$ and $\lambda_\bk=E_\bk/\eps_\bk$ for uniform axes, we find (Appendix~\ref{app:scatter})
\begin{align}
 R_{\st}&=\frac12 g^{\rm s}_{ij}\left(f_{ij}+\frac{f_i f_j}{\Delta}\right),\label{eq:Rs}\\
 R_{\un}&=-\frac{\lambda_\bk}{2}g^{\rm s}_{ij}
 \left(f_{ij}-\frac{f_i f_j}{\eps_\bk}\right).
\label{eq:Ru}
\end{align}
Repeated indices are summed. The curvature terms have opposite signs. The term proportional to $(\nabla_\bk f_\bk\cdot\nabla\theta)^2$ lowers both energies. At the band minimum only the trace of the metric survives and we recover Eq.~\eqref{eq:edgeR}. The uniform result coincides with the scalar potential for photon fluids with a spatially varying pump phase~\cite{Westerberg2016}.
Let us consider a ray with momentum $\bk_0=(\pi/2,0)$ incident along $x$ with impact parameter $y_0$. For the Gaussian rotation, integration of the transverse force along the unperturbed ray gives the deflection angle to leading order (Appendix~\ref{app:num})
\begin{equation}
 \delta\varphi_s(y_0)=-\frac{y_0}{\mathcal F_s}
 \left(1-\frac{y_0^2}{y_s^2}\right)e^{-y_0^2/\ell^2}.
 \label{eq:angle}
\end{equation}
Here $\mathcal F_s$ is the paraxial focal length and $y_s>0$ is the impact parameter at which the deflection changes sign. Positive angles denote deflection towards $+y$. For staggered axes, $y_{\st}=\ell\sqrt{1-J/\Delta}$ and
\begin{equation}
 \frac{1}{\mathcal F_{\st}}=-\frac{\sqrt\pi\,\beta}{\ell^3}
 \left(1-\frac{J}{\Delta}\right).
 \label{eq:focal}
\end{equation}
The corresponding expressions for uniform axes are given in Appendix~\ref{app:num}.
For a given dispersion and width of the rotation, the slope of the deflection angle at $y_0=0$ determines the strength $\beta$ of the attractive potential in Eq.~\eqref{eq:trap}. In particular, the inverse focal length is linear in $\beta$ even when the binding energy is exponentially small.
For staggered axes paraxial rays bend outwards, towards the attractive ring, whereas rays incident at larger impact parameters bend inwards [Fig.~\ref{fig:geometry}(c)]. Thus the rotation which binds a magnon at the band minimum acts as a diverging lens at $\bk_0$. For uniform axes paraxial rays converge although the band-edge potential is repulsive.
These angles refer to single rays. For the parameters of Fig.~\ref{fig:geometry}, the phase acquired across the rotation is small (Appendix~\ref{app:num}), so that diffraction prevents the formation of a focus. For a Gaussian beam, the mean deflection obtained from the spin-wave equations on the lattice agrees with Eqs.~\eqref{eq:Rs} and \eqref{eq:Ru}, averaged over the beam [Fig.~\ref{fig:geometry}(c)]. For staggered axes it is proportional to $\beta$ to leading order, and hence it measures the strength of the attractive potential also in the presence of diffraction.

\textbf{Conclusions}---We have shown that the real-space symplectic quantum metric relates magnon lensing and trapping in a collinear ferromagnet. For staggered axes, even a rotation at a single site binds a magnon through the change in the overlap of neighboring polarizations. For a smooth Gaussian rotation, the deflection of a beam measures the strength of the attractive potential, also when diffraction prevents the formation of a focus. Since the stability condition $A-4J>|g|$ implies $\chi_{\mathbf0}<|D|/(8J_{\rm ex})$ for staggered axes, both effects become sizable when the anisotropy is stronger than the exchange, as in Fig.~\ref{fig:geometry}. Our results open the way to controlling magnons through real-space quantum geometry and naturally extend to nonmagnetic systems such as driven photonic lattices, in which the pump phase plays the role of the axis orientation~\cite{Peano2016}.

\textbf{Acknowledgments.}
The author acknowledges support from national funds by FCT, Funda\c{c}\~{a}o para a Ci\^{e}ncia e Tecnologia, I.P., under the project UID/04564/2025, DOI 10.54499/UID/04564/2025.

\textbf{Data availability.} The data underlying Fig.~\ref{fig:geometry} and the code used for the calculations are available from the author upon reasonable request.

\textbf{AI Use Disclosure.}  Claude Opus 5.5 (Anthropic) and ChatGPT 6.2 (OpenAI) were used to assist with the revision of the manuscript, numerical implementation and plotting.
The author retains full responsibility for independently verifying the final scientific claims and for approving the manuscript.

\bibliography{magnon_geometry}

\section*{End Matter}

\emappendix{Spin-wave approximation and metric}\label{app:spin}With $S_i^z=S-b_i^\dagger b_i$ and $S_i^+\simeq\sqrt{2S}\,b_i$, the transverse anisotropy gives
\begin{equation}
	(\mathbf n_i\cdot\bS_i)^2\simeq S\,b_i^\dagger b_i+\tfrac S2\big(1+e^{2i\alpha_i}b_i^{\dagger2}+e^{-2i\alpha_i}b_i^2\big).
	\label{eq:anisotropy}
\end{equation}
For $S=1/2$ the anisotropy is constant. Equation~\eqref{eq:magnon} retains the leading terms in $S$. Exchange gives $4J$ on site and $-J$ per bond, so $M\geq(A-4J-|g|)I$ in Eq.~\eqref{eq:matrix}. Interactions can modify the harmonic results at small $S$.

For Eq.~\eqref{eq:mode}, omitting the momentum index, $w^\dagger\eta\partial_\theta w=2i\sinh^2r$ and $(\partial_\theta w)^\dagger\eta\partial_\theta w=-4\sinh^2r$. Projecting out $w$ gives $-\sinh^2 2r$. For two distinct partners the squeezed vacuum~\cite{Kamra2019} has amplitudes proportional to $(e^{2i\theta}\tanh r)^n$ in the basis $|n,n\rangle$ with $n$ magnons in each partner mode, so its angle metric is $4\,\mathrm{Var}(n)=\sinh^2 2r$ per pair. For a self-paired mode the vacuum metric is $\chi_\bk/2$.

\emappendix{Lattice binding and geometric potentials at the band minimum}\label{app:proof}The continuum edges are $\omega_{\un}=\sqrt{(A-4J)^2-g^2}$ and $\omega_{\st}=\Delta-4J$. The spin-wave equations are $M\Psi=\omega\eta\Psi$ with particle and hole amplitudes $\Psi=(u,v)^T$ and
\begin{equation}
	M=\begin{pmatrix}\hv&-g\U\\-g\U^\dagger&\hv\end{pmatrix},
	\qquad \hv=A I-J\adj,
	\label{eq:matrix}
\end{equation}
where $\U$ is diagonal with $\U_{ii}=e^{2i\alpha_i}$. Replacing $\hv$ by its lower bound $(A-4J)I$ gives $M-\omega\eta\geq(A-4J-\sqrt{g^2+\omega^2})I$, which excludes $0<\omega<\omega_{\un}$ for any axes.

Let $C=\cosh r_{\mathbf0}$ and $B=\sinh r_{\mathbf0}$, so that $\chi_{\mathbf0}=4B^2C^2$. Set $u_i=C\psi_i$, $v_i=B e^{-2i\alpha_i}\psi_i$ and $z_i=e^{-2i\theta_i}$. Using $(A-4J-\omega_s)C=gB$ and $(A-4sJ+\omega_s)B=gC$ we find
\begin{equation}
	\begin{aligned}
		\langle\Psi,(M-\omega_s\eta)\Psi\rangle
		&=J\sum_{\langle ij\rangle}\big[C^2|\psi_i-\psi_j|^2\\
		&\quad+sB^2|z_i\psi_i-z_j\psi_j|^2\big].
	\end{aligned}
	\label{eq:bond}
\end{equation}
For staggered axes choose $\psi=1$ on a disk of radius $L_0$ containing a bond with $\mathcal D_{ij}>0$. Its contribution is $-JB^2|z_i-z_j|^2=-J\mathcal D_{ij}/C^2<0$. Put $\psi_i=\ln(L_1/|\bx_i|)/\ln(L_1/L_0)$ for $L_0<|\bx_i|<L_1$ and zero beyond $L_1$. The first sum is $O(1/\ln(L_1/L_0))$ since a shell of radius $l$ contains $O(l)$ bonds with differences $O(1/[l\ln(L_1/L_0)])$.

The minimum of the spectrum of $M-\omega\eta$ therefore crosses zero between zero and $\omega_{\st}$. At the crossing the unperturbed operator is strictly positive and the perturbation is compact since its on-site blocks vanish at infinity. The zero is discrete and $\omega\langle\Psi,\eta\Psi\rangle=\langle\Psi,M\Psi\rangle>0$.

For a smooth rotation let $\psi=e^{i\nu\theta}\phi$ with real $\phi$. Minimizing Eq.~\eqref{eq:bond} over $\nu$ gives $\nu=2sB^2/(C^2+sB^2)$. The resulting coefficient of $J\phi^2|\nabla\theta|^2$ is $s\chi_{\mathbf0}/(C^2+sB^2)$, yielding Eq.~\eqref{eq:edgeR}. Given a staggered magnet with $r=r_{\mathbf0}$ and gap $\omega_*=\omega_{\st}$, take a uniform magnet with $J_{\un}=J/\cosh 2r$, $g_{\un}=\omega_*\sinh 2r$ and $h_{\un}=\omega_*e^{2r}$. Both dispersions are $\omega_*+J|\bk|^2+O(k^4)$ with identical band-edge spinors, yet $R_{\un}=-R_{\st}/\cosh^2 2r$.

\emappendix{Geometric potentials at finite momentum}\label{app:scatter}For a constant gradient $\gA=\nabla\theta$, the rotation of the boson operators gives $\eps_+=A+f_{\bk+\gA}$ and $\eps_-=A+s f_{\bk-\gA}$. The positive-norm branch is
\begin{equation}
	E(\bk;\gA)=\frac{\eps_+-\eps_-}{2}
	+\sqrt{\left(\frac{\eps_++\eps_-}{2}\right)^2-g^2}.
	\label{eq:local}
\end{equation}
For a smooth rotation we use this dispersion locally. Writing $V=\nabla_\bk f_\bk\cdot\gA$ and $F=f_{ij}\mathcal A_i\mathcal A_j$, we obtain to second order
\begin{align}
	E_{\st}(\bk;\gA)&=E_\bk+\frac{A}{\Delta}V+\frac F2-\frac{g^2 V^2}{2\Delta^3},\label{eq:expst}\\
	E_{\un}(\bk;\gA)&=E_\bk+V+\frac{\eps_\bk}{2E_\bk}F .\label{eq:expun}
\end{align}
The linear term is $\lambda_\bk\gA\cdot\nabla_\bk E_\bk$ with $\lambda_\bk=A/\Delta$ for staggered axes and $\lambda_\bk=E_\bk/\eps_\bk$ for uniform axes~\cite{DugaevBruno2007}. The canonical transformation generated by
\begin{equation}
	G(\bx,\bp)=\bx\cdot\bp-\lambda_\bp\theta(\bx)
	\label{eq:generating}
\end{equation}
removes it and reduces to the identity far from the texture. Indeed, the new momentum $\bp$ and position $\mathbf X$ obey $\bk=\bp-\lambda_\bp\gA$ and $\mathbf X=\bx-\theta\nabla_\bp\lambda_\bp$. For uniform axes use $\partial_{k_i}\partial_{k_j} E_\bk=f_{ij}/\lambda_\bk-g^2f_i f_j/E_\bk^3$. Substitution gives Eqs.~\eqref{eq:Rs} and \eqref{eq:Ru}. Replacing $\bx$ by $\mathbf X$ in $R$ only affects higher gradient orders. For the photon fluid of Ref.~\cite{Westerberg2016}, with mixing angle $\xi=2ir_{\mathbf0}$, pump phase $\pm2\theta$ and $(2m)^{-1}=J$, the scalar potential $W$ enters as $\cos\xi\,W=J\cosh(2r_{\mathbf0})\tanh^2(2r_{\mathbf0})|\nabla\theta|^2=R_{\un}(\mathbf0)$.

As an independent check, we obtain the same potentials from the second-order amplitude for elastic scattering by the rotation.

\emappendix{Bound mode and beam deflection}\label{app:num}Eliminating $v$ from the spin-wave equations gives $L(\omega)u=0$ with
\begin{equation}
	L(\omega)=\hv-\omega-g^2\U(\hv+\omega)^{-1}\U^\dagger .
	\label{eq:schur}
\end{equation}
As $L(0)>0$ and $L'(\omega)<0$ for $\omega\geq0$, the first zero of the lowest eigenvalue yields the bound mode in Fig.~\ref{fig:geometry}(b). We reconstruct $v=g(\hv+\omega)^{-1}\U^\dagger u$ and check both spin-wave equations and convergence with lattice size.

Let $v_s=\partial_{k_x}E_{\bk_0}$ be the group velocity at $\bk_0$ and $\eps_*=\eps_{\bk_0}=A-2J$. Equations~\eqref{eq:Rs} and \eqref{eq:Ru} give
\begin{equation}
	\frac{R_s}{v_s}=\frac{\Gamma_s}{2}
	\left[(\partial_y\theta)^2+2\zeta_s(\partial_x\theta)^2\right],
	\label{eq:rayR}
\end{equation}
where $(\Gamma_{\st},\zeta_{\st})=(-\chi_{\mathbf0},J/\Delta)$ and $(\Gamma_{\un},\zeta_{\un})=(\lambda_{\bk_0}^2\chi_{\bk_0},-J/\eps_*)$.
Since $\partial^2_{k_y}E_{\bk_0}=v_s$ in lattice units, the leading angular deflection equals the transverse impulse,
\begin{equation}
	\delta\varphi_s(y_0)=-\frac{1}{v_s}\frac{\partial}{\partial y_0}
	\int_{-\infty}^{\infty} R_s(\bk_0,x,y_0)\,dx .
	\label{eq:impulse}
\end{equation}
Equation~\eqref{eq:gauss} gives
\begin{equation}
	\frac{1}{v_s}\int_{-\infty}^{\infty}R_s\,dx
	=\frac{\sqrt\pi\,\theta_0^2\Gamma_s}{2\ell}
	e^{-y_0^2/\ell^2}\left(\frac{y_0^2}{\ell^2}+\zeta_s\right).
	\label{eq:integral}
\end{equation}
Differentiating yields Eq.~\eqref{eq:angle} with $y_s^2=\ell^2(1-\zeta_s)$ and $\mathcal F_s^{-1}=\sqrt{\pi}\,\theta_0^2\Gamma_s(1-\zeta_s)/\ell^3$. The negative of Eq.~\eqref{eq:integral} is the phase acquired across the rotation.

\end{document}